\documentclass[aps,prd,reprint,groupedaddress,amsmath,amssymb,nofootinbib]{revtex4-2}
\usepackage{graphicx}
\usepackage{microtype}
\usepackage{xcolor}
\definecolor{linkblue}{RGB}{0,58,135}
\usepackage[colorlinks=true,allcolors=linkblue]{hyperref}
\hypersetup{
  pdftitle={Spin-resolved spectra of phi and K*0 mesons in hot magnetized quark matter},
  pdfauthor={Xinyang Wang, Zhaolu Ouyang, and Minghua Wei}
}

\newcommand{\dd}{\mathrm d}
\newcommand{\GeV}{\,\mathrm{GeV}}

\begin{document}

\title{Spin-resolved spectra of \texorpdfstring{$\phi$}{φ} and \texorpdfstring{$K^{*0}$}{K*0} mesons in hot magnetized quark matter}

\author{Xinyang Wang}
\email{wangxy@aust.edu.cn}
\author{Zhaolu Ouyang}
\email{616926879@qq.com}
\author{Minghua Wei}
\email{weiminghua@aust.edu.cn}
\affiliation{Center for Fundamental Physics, School of Mechanics and Optoelectronic Physics,\\
  Anhui University of Science and Technology, Huainan, Anhui 232001, China}

\begin{abstract}
We calculate the spin-resolved spectra of $\phi$ and $K^{*0}$ mesons at rest in hot magnetized quark matter using the three-flavor Nambu--Jona-Lasinio model. The Bose--Einstein occupations of the three spin states give a larger longitudinal fraction for $K^{*0}$ than for $\phi$. Weighting each occupation by its pole residue reverses this ordering because the ratio of the longitudinal residue to the mean transverse residue is smaller for $K^{*0}$. For unmixed vector modes with sharp quark levels, the residues of poles approaching their pair thresholds as $B\to0$ tend to the ratio $Z_0:Z_+:Z_-=1:4:4$. The longitudinal fraction of the pole weight thus tends to $1/9$ even as the total pole weight vanishes. The quark--antiquark continuum accounts for a larger share of the thermal spectral weight in the $K^{*0}$ channel. Including the continuum up to $5\GeV$, we find that the longitudinal fraction is larger for $K^{*0}$ at 150~MeV and for $\phi$ at 200~MeV. We obtain this result at $eB/m_\pi^2=1$, 5, and 10. In an exploratory calculation that also includes positive-frequency scattering at $eB=5m_\pi^2$, the $K^{*0}$ fraction is larger at both temperatures.
\end{abstract}

\maketitle

\section{Introduction}
\label{sec:intro}
In noncentral collisions of relativistic heavy ions, spin--orbit interactions can transfer part of the initial orbital angular momentum to quark spin~\cite{LiangPolarization,LiangAlignment}. The resulting hadron polarization depends on the rotation of the medium and on gradients of the inverse-temperature four-vector~\cite{Becattini2008,Becattini2013,Becattini2024Review}. STAR observed global $\Lambda$ and $\bar\Lambda$ polarization at $\sqrt{s_{NN}}=7.7$--$62.4$~GeV~\cite{STARLambda2017} and a smaller polarization at 200~GeV~\cite{STARLambda2018}. The component of the polarization along the beam also varies with the azimuthal angle of the hyperon~\cite{STARLocal2019}.

For a spin-one meson, the spin density matrix element $\rho_{00}$ gives the probability of zero spin projection along the chosen quantization axis. Spin alignment ($\rho_{00}\ne 1/3$) can occur even in the absence of net polarization. For $\phi$ and $K^{*0}$ decays into two pseudoscalars, the angular distribution is~\cite{LiangAlignment,STARVector2008,ALICE2020}
\begin{equation}
 \frac{1}{N}\frac{\dd N}{\dd\cos\theta^*}
 =\frac34\left[(1-\rho_{00})+(3\rho_{00}-1)\cos^2\theta^*\right],
 \label{eq:decay}
\end{equation}
where $\theta^*$ is the angle between the quantization axis and the momentum of either daughter in the meson rest frame. Early STAR measurements in Au+Au collisions at 200~GeV were consistent with $\rho_{00}=1/3$ for both $\phi$ and $K^{*0}$~\cite{STARVector2008}. At low transverse momentum in Pb--Pb collisions at 2.76~TeV, ALICE found that $\rho_{00}$ fell below $1/3$ by about $3\sigma$ for $K^{*0}$ and $2\sigma$ for $\phi$~\cite{ALICE2020}. In the beam energy scan, STAR measured $\rho_{00}$ significantly above $1/3$ for $\phi$ and consistent with $1/3$ for $K^{*0}$~\cite{STAR2023}. In Pb--Pb collisions at 5.02~TeV, ALICE observed a small transverse polarization of inclusive $J/\psi$ mesons relative to the event plane~\cite{ALICEJpsi2023} and measured the spin alignment of $D^{*+}$ mesons~\cite{ALICEDstar2025}. For reviews of polarization and spin alignment measurements, see Refs.~\cite{Mohanty2021,Niida2026}. Comparisons between experiments must account for the choice of spin axis, momentum acceptance, and decay channel.

In quark coalescence models, the meson spin density matrix depends on the polarization of the constituent quarks and on correlations between their spins~\cite{ShengCoalescence,Lv2024Correlations}. For the $\phi$ meson, fluctuating strong-interaction fields can generate such correlations~\cite{ShengField2020}. Kinetic calculations relate spin alignment to the anisotropy of local field correlations~\cite{ShengAlignment,ShengTransport}. In-medium correlation functions provide access to spin observables~\cite{Dong2024,ShengHolographic}, including the polarization of thermal dileptons in rotating or magnetized matter~\cite{He2026}. A coalescence study compared the spin alignment of $\phi$ and $K^{*0}$ mesons for anisotropic quark or hadron distributions~\cite{Dong2026Coalescence}. For a review of alignment induced by strong fields and shear, see Ref.~\cite{Sheng2025Review}. Hydrodynamic gradients, electromagnetic fields, spin-dependent fragmentation~\cite{Mohanty2021}, and glasma fields~\cite{Kumar:2023ghs} can all contribute to spin alignment.

Transport calculations predict strong electromagnetic fields early in noncentral collisions~\cite{Skokov2009}, with sizable event-by-event fluctuations~\cite{DengHuang2012}. The lifetime of the magnetic field depends on the electromagnetic response of the medium~\cite{Tuchin2013}. Comparing equilibrium results with data therefore requires knowledge of the field history~\cite{Li2023Field}. In the Nambu--Jona-Lasinio (NJL) model, Landau quantization of quarks splits the masses of the different $\rho$-meson polarizations~\cite{Liu2015}. A magnetic field can also affect spin alignment through Debye screening~\cite{Sahoo2025Field} and mix neutral pseudoscalar and vector mesons~\cite{Carlomagno2022}. Quenched SU(3) lattice calculations give the energies of the individual $K^{*0}$ spin states and the $K^{*0}$ magnetic moment~\cite{Luschevskaya2026}. A three-flavor NJL calculation extracted the spin alignment of the $\phi$ meson from its spectrum~\cite{Sheng2024}. A hadronic model study examined how thresholds and energy weights affect the spectral moments of $\phi$ and $K^{*0}$ mesons~\cite{Yu2026Thresholds}.

The pole masses determine the thermal occupations of the spin states at fixed temperature. The contribution of each state to the current spectrum also depends on its residue. We investigate whether these two ways of weighting the spin states lead to the same ordering of the longitudinal fractions for $\phi$ and $K^{*0}$. The equal charges of the $d$ and $s$ quarks give the two channels the same magnetic scale at a given field. Using a common vector coupling in the three-flavor NJL model, we isolate the effects of unequal constituent quark masses on the pole and continuum contributions, particularly near the pair-production thresholds.

\section{Theoretical framework}
\label{sec:model}
\subsection{Model and parameter set}
We consider mesons at rest in quark matter at temperature $T$ and zero chemical potential. We denote the magnitude of the electron charge by $e>0$. The uniform magnetic field $\boldsymbol{B}=B\hat{\boldsymbol{z}}$, with $eB>0$, defines the spin quantization axis. We use the metric $g^{\mu\nu}=\mathrm{diag}(1,-1,-1,-1)$ and the Landau gauge $A^\mu=(0,-By,0,0)$. For the flavor triplet $\psi=(\psi_u,\psi_d,\psi_s)^T$, the terms of the three-flavor NJL Lagrangian~\cite{NJL1961,Rehberg1996} that contribute to the scalar mean field and the unmixed vector correlators are
\begin{equation}
 \begin{aligned}
  \mathcal L_{\rm tr}
  &=\bar\psi(i\gamma^\mu D_\mu-\hat m)\psi\\
  &\quad+G_S\sum_{a=0}^8\left[(\bar\psi\lambda^a\psi)^2+
                      (\bar\psi i\gamma_5\lambda^a\psi)^2\right]\\
  &\quad-\frac{g}{4}\sum_{a=0}^8(\bar\psi\gamma_\mu\lambda^a\psi)
                                (\bar\psi\gamma^\mu\lambda^a\psi)\\
  &\quad-K\Big\{\det\nolimits_f[\bar\psi(1+\gamma_5)\psi]\\
  &\qquad\qquad+\det\nolimits_f[\bar\psi(1-\gamma_5)\psi]\Big\}.
 \end{aligned}
 \label{eq:lagrangian}
\end{equation}
Here $D_\mu=\partial_\mu+i\hat q A_\mu$, $\hat q=\mathrm{diag}(q_u,q_d,q_s)=e\,\mathrm{diag}(2,\allowbreak-1,-1)/3$, and $\hat m=\mathrm{diag}(m_u,m_d,m_s)$. The eight Gell-Mann matrices are supplemented by $\lambda^0=\sqrt{2/3}\,\mathbf 1_3$. The 't~Hooft determinant mixes the three flavors. The axial-vector channel does not enter this truncation. The coupled quark gap equations are~\cite{Rehberg1996}
\begin{equation}
 \begin{gathered}
  M_f=m_f-4G_S\sigma_f+2K\sigma_g\sigma_h,\\
  \sigma_f=\langle\bar f f\rangle,\qquad \{f,g,h\}=\{u,d,s\}.
 \end{gathered}
 \label{eq:gap}
\end{equation}
The current and constituent masses of flavor $f$ are denoted by $m_f$ and $M_f$, respectively.

We regularize the quark loops using the Pauli--Villars (PV) prescription~\cite{PV1949} with coefficients $(c_0,c_1,c_2,c_3)=(1,-3,3,-1)$~\cite{Sheng2024}. With $\alpha_n=2-\delta_{n0}$, the condensate reads
\begin{equation}
 \begin{aligned}
  \sigma_f(T,B)&=-\frac{N_c |q_f B| M_f}{2\pi^2}
      \sum_{n=0}^{\infty}\alpha_n\int_0^\infty\dd p_z\\
   &\quad\times\sum_{j=0}^3c_j\frac{1-2n_F(E_{f,n,j})}{E_{f,n,j}},\\
  E_{f,n,j}&=\sqrt{p_z^2+M_f^2+2n|q_f B|+j\Lambda^2},\\
  n_F(E)&=\frac{1}{e^{E/T}+1}.
 \end{aligned}
 \label{eq:condensate}
\end{equation}
Only one spin state contributes to the lowest Landau level, so $\alpha_0=1$. In the two-flavor NJL model, leaving the thermal term unregulated can cause the chiral condensate to change sign at high temperature~\cite{Xue2022Thermal}. A cutoff on the thermal term can in turn introduce artifacts in the high-temperature equation of state~\cite{Tang2026Thermal}. In Eq.~\eqref{eq:condensate} we apply the same PV subtraction to the vacuum and thermal parts of the condensate. The 't~Hooft interaction couples all three gap equations, so we solve for $M_u$ as well as $M_d$ and $M_s$, even though only the latter two enter the meson loops.

Following Ref.~\cite{Sheng2024}, we use the scalar parameters and projected vector coupling
\begin{equation}
 \begin{aligned}
  m_u=m_d&=0.0103\GeV, & m_s&=0.2369\GeV,\\
  \Lambda&=0.7812\GeV, & G_S\Lambda^2&=4.90,\\
  K\Lambda^5&=129.8, & g\Lambda^2&=18.68.
 \end{aligned}
 \label{eq:parameters}
\end{equation}
We denote the vector coupling quoted in Ref.~\cite{Sheng2024} by $G_V^{\rm ref}$, with $G_V^{\rm ref}\Lambda^2=-4.67$. Matching the spatial vector kernel of that work fixes $g=-4G_V^{\rm ref}$. Inserting $G_V^{\rm ref}$ directly into the Lagrangian given there would yield a coefficient opposite in sign to $-g/4=G_V^{\rm ref}$ in Eq.~\eqref{eq:lagrangian}. We set $N_c=3$ and $m_\pi=0.138\GeV$ and neglect anomalous magnetic moments. Using the same vector coupling in both channels, we obtain the vacuum masses $M_\phi\simeq1.020\GeV$ and $M_{K^{*0}}\simeq0.847\GeV$ without fitting the $K^{*0}$ mass.

For the unequal-mass quark loop in Sec.~\ref{sec:meson_gap}, we use the PV replacements
\begin{equation}
 \begin{aligned}
  M_f^2&\to M_f^2+j\Lambda^2,\\
  M_{f'}^2&\to M_{f'}^2+j\Lambda^2,\\
  M_f M_{f'}&\to M_f M_{f'}+j\Lambda^2.
 \end{aligned}
 \label{eq:pv}
\end{equation}
The two quark lines carry the same regulator index $j$. To obtain the mixed mass term, consider a Euclidean Dirac operator satisfying $D_E^\dagger=\gamma_5D_E\gamma_5$. The operators $D_\pm=D_E\pm i\gamma_5\sqrt{j}\Lambda$ satisfy $D_\pm^\dagger D_\pm=D_E^\dagger D_E+j\Lambda^2$. We use the same sign on both lines and average over the two choices. The vector trace then contains $M_fM_{f'}+j\Lambda^2$. Since NJL spectra depend on the regulator~\cite{Avancini2019}, we use the same prescription in both channels.

\subsection{Quark propagator and polarization-dependent meson masses}
\label{sec:meson_gap}
We evaluate the meson correlators in the random-phase approximation (RPA)~\cite{Rehberg1996,Sheng2024}. As in studies of scalar and pseudoscalar mesons in a magnetic field~\cite{Liu2018Landau}, we expand the quark propagator in Landau levels. For $X=(t,x,y,z)$ and $X'=(t',x',y',z')$, the quark propagator factorizes into a Schwinger phase~\cite{Schwinger1951} and a translation-invariant part,
\begin{equation}
 \begin{aligned}
  S_f^F(X,X')&=i e^{i\Phi_f(X,X')}\widehat S_f(X-X'),\\
  \Phi_f(X,X')&=-\frac{q_fB}{2}(x-x')(y+y').
 \end{aligned}
 \label{eq:schwinger_phase}
\end{equation}
The phase is the line integral $-q_f\int_{X'}^X A_\mu\,\dd x^\mu$ along the straight path from $X'$ to $X$. Equation~\eqref{eq:schwinger_phase} displays the overall factor $i$ in the Feynman propagator explicitly.

At zero chemical potential, the translation-invariant part of the propagator has the momentum-space representation~\cite{Miransky2015}
\begin{align}
 \widehat S_f(\zeta,\boldsymbol p)
 &=e^{-p_\perp^2/|q_{f}B|}\sum_{n=0}^{\infty}(-1)^n \nonumber\\
 &\quad\times\frac{\mathcal D_{f,n}(\zeta,\boldsymbol p)}
 {\zeta^2-p_z^2-M_f^2-2n|q_{f}B|},\label{eq:quark_propagator}\\
 \mathcal D_{f,n}
 &=2(\zeta\gamma^0-p_z\gamma^3+M_f)\nonumber\\
 &\quad\times\left[\mathcal P_{f,+}L_n(u_f)-\mathcal P_{f,-}L_{n-1}(u_f)\right]\nonumber\\
 &\quad+4(\boldsymbol p_\perp\!\cdot\!\boldsymbol\gamma_\perp)L_{n-1}^{1}(u_f),
 \label{eq:propagator_numerator}
\end{align}
\begin{equation}
 \mathcal P_{f,\pm}=\frac{1\pm i \mathrm{sgn}(q_fB)\gamma^1\gamma^2}{2},\quad
 u_f=\frac{2p_\perp^2}{|q_{f}B|}.
 \label{eq:spin_projectors}
\end{equation}
Here $p_\perp^2=p_x^2+p_y^2$, $\boldsymbol p_\perp\!\cdot\!\boldsymbol\gamma_\perp=p_x\gamma^1+p_y\gamma^2$, and $L_n^\alpha$ is a generalized Laguerre polynomial, with $L_n=L_n^0$ and $L_{-1}^\alpha=0$. The Feynman prescription is understood on the real energy axis. At nonzero temperature we set $\zeta=i\omega_r$, where $\omega_r=(2r+1)\pi T$. The constituent mass is the self-consistent $M_f(T,B)$ obtained from Eq.~\eqref{eq:gap}.

We use $K$ as a channel label for $K^{*0}$ and define the currents $j_\phi^\mu=\bar s\gamma^\mu s$ and $j_K^\mu=\bar s\gamma^\mu d$. The corresponding flavor pairs are $(f,f')=(s,s)$ and $(d,s)$, respectively. Since $q_d=q_s$, the Schwinger phases cancel in both loops, $\Phi_f(X,X')+\Phi_{f'}(X',X)=0$. The neutral correlators are therefore translation invariant. Both channels have the same magnetic scale $b=|q_sB|=|q_dB|=|eB|/3$ and the same Laguerre argument $u=u_f=u_{f'}=2p_\perp^2/b$.

Under the continuation $t=-i\tau$, we retain the spatial Minkowski gamma matrices in the currents. We Fourier transform $\langle T_\tau j^i(\tau)j^{k\dagger}(0)\rangle$ with the factor $e^{i\nu_l\tau}$. At zero chemical potential, the projected traces are invariant under simultaneous reversal of the two internal frequencies. Relabeling $r\to-r-1$ gives the unregularized one-loop tensor
\begin{equation}
 \begin{aligned}
  &\Pi_{ff'}^{\mu\nu}(i\nu_l)=-N_cT\sum_r\int\frac{\dd^3p}{(2\pi)^3}\\
  &\quad\times\operatorname{tr}_D\!\left[\gamma^\mu\widehat S_f(\zeta,\boldsymbol p)
              \gamma^\nu\widehat S_{f'}(\zeta+i\nu_l,\boldsymbol p)\right],
 \end{aligned}
 \label{eq:vector_loop}
\end{equation}
where $\nu_l=2l\pi T$ is a bosonic Matsubara frequency. We use the spatial basis $\boldsymbol e_0=(0,0,1)$ and $\boldsymbol e_\pm=(1,\pm i,0)/\sqrt2$~\cite{Wang2024Circular}. Our convention for circular polarization is fixed by the projection $\Pi_{ff',\lambda}=e_\lambda^{i*}\Pi_{ff'}^{ij}e_\lambda^j$, with the complex conjugate on the first polarization vector.

The longitudinal vertex $\gamma^3$ commutes with the spin projectors, whereas a transverse vertex interchanges them, $\gamma^{1,2}\mathcal P_{f,\pm}=\mathcal P_{f,\mp}\gamma^{1,2}$. At zero transverse meson momentum, the Gaussian factors combine to give $e^{-u}$. Angular integration in the transverse plane gives the radial measure $b\,\dd u/(8\pi)$. Before integrating over momentum, we write the tensor as
\begin{equation}
 \begin{aligned}
  &\Pi_{ff'}^{\mu\nu}(i\nu_l)=-N_c T \sum_r \int \frac{\dd^3p}{(2\pi)^3} e^{-u}
  \sum_{n,m=0}^\infty (-1)^{n+m}\\
  &\qquad\times
  \frac{\mathcal{T}^{\mu\nu}_{ff';nm}}
       {(\omega_r^2 + E_{f,n}^2)[(\omega_r+\nu_l)^2 + E_{f',m}^2]},
 \end{aligned}
\end{equation}
where
\begin{equation}
 \begin{aligned}
  \mathcal{T}^{\mu\nu}_{ff';nm} &= \operatorname{tr}_D \left[
    \gamma^\mu \mathcal{D}_{f,n}(\zeta,\boldsymbol p)
    \gamma^\nu \mathcal{D}_{f',m}(\zeta',\boldsymbol p) \right],\\
  \zeta' &= \zeta + i\nu_l,
 \end{aligned}
\end{equation}
and the quark energies are
\begin{equation}
 \begin{aligned}
  E_{f,n} &= \sqrt{p_z^2 + M_f^2 + 2nb},\\
  E_{f',m} &= \sqrt{p_z^2 + M_{f'}^2 + 2mb}.
 \end{aligned}
\end{equation}
For both $d$ and $s$ quarks, $\mathrm{sgn}(q_f B)=-1$.
Writing $L_k^\alpha=L_k^\alpha(u)$ and $L_k=L_k^0$, we obtain the longitudinal trace
\begin{equation}
 \begin{aligned}
  \mathcal T^{(0)}_{ff';nm}
  &=\operatorname{tr}_D[\gamma^3\mathcal D_{f,n}
                          \gamma^3\mathcal D_{f',m}]\\
  &=8 X_\parallel (L_nL_m+L_{n-1}L_{m-1})\\
  &\quad-64p_\perp^2 L_{n-1}^1 L_{m-1}^1 ,
 \end{aligned}
\end{equation}
where we define
\begin{equation}
 \begin{aligned}
  X_\parallel&=\zeta\zeta'+p_z^2-M_fM_{f'},\\
  X_\perp&=\zeta\zeta'-p_z^2-M_fM_{f'}.
 \end{aligned}
\end{equation}
With $\gamma^\pm=(\gamma^1\pm i\gamma^2)/\sqrt{2}$,
the circular projections are
\begin{equation}
 \begin{aligned}
  \mathcal T^{(\lambda)}_{ff';nm}
  &=\operatorname{tr}_D[\gamma^{-\lambda}\mathcal D_{f,n}
                          \gamma^\lambda\mathcal D_{f',m}]\\
  &=-16 X_\perp
  \begin{cases}
     L_{n-1}L_m, & \lambda=+1,\\
     L_nL_{m-1}, & \lambda=-1.
  \end{cases}
 \end{aligned}
\end{equation}
Both circular traces vanish when the quark and antiquark occupy the lowest Landau level. For the radial integrals we use the orthogonality relations
\begin{equation}
 \begin{aligned}
  \int_0^\infty\dd u\,e^{-u}L_n(u)L_m(u)&=\delta_{nm},\\
  \int_0^\infty\dd u\,u e^{-u}L_{n-1}^{1}(u)L_{m-1}^{1}(u)&=n\delta_{nm}.
 \end{aligned}
 \label{eq:laguerre_orthogonality}
\end{equation}
The second integral vanishes if either index is zero. These relations restrict the longitudinal mode to equal Landau indices and the circular modes to adjacent indices,
\begin{equation}
 \begin{aligned}
  (n_f,n_{f'})_0&=(n,n),\\
  (n_f,n_{f'})_+&=(n+1,n),\\
  (n_f,n_{f'})_-&=(n,n+1).
 \end{aligned}
 \label{eq:selection}
\end{equation}
After radial integration, the longitudinal trace is $8\alpha_n X_\parallel-32bn$. For each circular projection, $(-1)^{n+m}=-1$ reverses the sign of the trace, giving $16X_\perp$. With the PV replacements in Eq.~\eqref{eq:pv}, we define
\begin{equation}
 \begin{aligned}
  A_{\lambda nj}&=E_{f,n_f,j},\qquad B_{\lambda nj}=E_{f',n_{f'},j},\\
  \eta_{0n}&=\frac{\alpha_n}{2},\qquad \eta_{\pm n}=1,\\
  \mathcal C_{0nj}^{ff'}&=M_fM_{f'}+j\Lambda^2+2nb-p_z^2,\\
  \mathcal C_{\pm nj}^{ff'}&=M_fM_{f'}+j\Lambda^2+p_z^2.
 \end{aligned}
 \label{eq:landau_trace}
\end{equation}
The energies $A_{\lambda nj}$ and $B_{\lambda nj}$ are evaluated at the levels selected by Eq.~\eqref{eq:selection}. The factor $\eta_{0n}$ accounts for the reduced spin degeneracy at $n=0$. Each circular projection already selects the allowed spins.

Using the symmetry of the integrand under $p_z\to-p_z$, we obtain
\begin{equation}
 \begin{aligned}
  &\Pi_{ff',\lambda}(i\nu_l)=
  -\frac{2N_cb}{\pi^2}\sum_{j=0}^3c_j\sum_{n=0}^{\infty}\eta_{\lambda n}\int_0^\infty\dd p_{z}\\
  &\qquad\times T\sum_r
  \frac{\zeta(\zeta+i\nu_l)-\mathcal C_{\lambda nj}^{ff'}}
  {(\zeta^2-A_{\lambda nj}^2)[(\zeta+i\nu_l)^2-B_{\lambda nj}^2]}.
 \end{aligned}
 \label{eq:loop_before_sum}
\end{equation}

For the analytic continuation to $w=\omega+i0^+$, we abbreviate the two quark energies as $A=A_{\lambda nj}$ and $B=B_{\lambda nj}$ and introduce
\begin{equation}
 \begin{aligned}
  U(A,B;w)&=\frac{(A+B)[1-n_F(A)-n_F(B)]}{(A+B)^2-w^2},\\
  V(A,B;w)&=\frac{(A-B)[n_F(A)-n_F(B)]}{(A-B)^2-w^2}.
 \end{aligned}
 \label{eq:thermal_uv}
\end{equation}
Evaluating the Matsubara sums~\cite{Wang2021Tensor} and analytically continuing $i\nu_l\to w$, we obtain
\begin{equation}
 \begin{aligned}
  \left.T\!\sum_r\!\frac{1}{(\zeta^2-A^2)[(\zeta+i\nu_l)^2-B^2]}
  \right|_{i\nu_l\to w}\!&=\frac{U+V}{2AB},\\
  \left.T\!\sum_r\!\frac{\zeta(\zeta+i\nu_l)}{(\zeta^2-A^2)[(\zeta+i\nu_l)^2-B^2]}
  \right|_{i\nu_l\to w}\!&=-\frac{U-V}{2}.
 \end{aligned}
 \label{eq:matsubara_identities}
\end{equation}
The denominators of $U$ and $V$ correspond to pair creation or annihilation and to thermal scattering, respectively. Substituting Eq.~\eqref{eq:matsubara_identities} into Eq.~\eqref{eq:loop_before_sum} gives
\begin{equation}
 \begin{aligned}
  \mathcal F(A,B;\mathcal C,w)&=
      \left(1+\frac{\mathcal C}{AB}\right)U(A,B;w)\\
  &\quad-\left(1-\frac{\mathcal C}{AB}\right)V(A,B;w),\\
  \Pi_{ff',\lambda}(w)&=
      \frac{N_cb}{\pi^2}\sum_{j=0}^3c_j\sum_{n=0}^{\infty}\eta_{\lambda n}\\
  &\quad\times\int_0^\infty\dd p_{z}\,
         \mathcal F(A,B;\mathcal C_{\lambda nj}^{ff'},w).
 \end{aligned}
 \label{eq:general_vector_kernel}
\end{equation}
We use $\Pi$ for both the Euclidean function and its analytic continuation. At each $n$, we combine the four PV terms, including their thermal factors, before taking the ultraviolet limits.

For the longitudinal $\phi$ mode, $A_{0nj}=B_{0nj}=E_{s,n,j}$, so $V(A,B;w)$ vanishes for $w\ne0$. With $h_{s,n,j}=M_s^2+2nb+j\Lambda^2$, the two independent kernels are
\begin{equation}
 \begin{aligned}
  &\Pi_{\phi,0}(w)=
    \frac{2N_cb}{\pi^2}\sum_{j=0}^3c_j\sum_{n=0}^{\infty}\alpha_n\int_0^\infty\dd p_{z}\\
  &\quad\times\frac{h_{s,n,j}[1-2n_F(E_{s,n,j})]}
                  {E_{s,n,j}[4E_{s,n,j}^2-w^2]},\\
  &\Pi_{\phi,+}(w)=\Pi_{\phi,-}(w)=
    \frac{N_cb}{\pi^2}\sum_{j=0}^3c_j\sum_{n=0}^{\infty}\,\int_0^\infty\dd p_{z}\\
  &\quad\times\mathcal F(E_{s,n+1,j},E_{s,n,j};p_z^2+M_s^2+j\Lambda^2,w).
 \end{aligned}
 \label{eq:phi_kernels}
\end{equation}
Interchanging $A$ and $B$ leaves both $U$ and $V$ unchanged, so the two circular modes are degenerate. Scattering contributes to both modes because the quarks occupy adjacent Landau levels. For the longitudinal mode, taking $A\to B$ at $w\ne0$ does not determine the static response.

For $K^{*0}$, the three kernels depend on the distinct energies of the $d$ and $s$ quarks,
\begin{equation}
 \begin{aligned}
  &\Pi_{K,0}(w)=
   \frac{N_cb}{2\pi^2}\sum_{j=0}^3c_j\sum_{n=0}^{\infty}\alpha_n\int_0^\infty\dd p_{z}\\
  &\quad\times\mathcal F(E_{d,n,j},E_{s,n,j};M_dM_s+j\Lambda^2+2nb-p_z^2,w),\\
  &\Pi_{K,+}(w)=
   \frac{N_cb}{\pi^2}\sum_{j=0}^3c_j\sum_{n=0}^{\infty}\,\int_0^\infty\dd p_{z}\\
  &\quad\times\mathcal F(E_{d,n+1,j},E_{s,n,j};p_z^2+M_dM_s+j\Lambda^2,w),\\
  &\Pi_{K,-}(w)=
   \frac{N_cb}{\pi^2}\sum_{j=0}^3c_j\sum_{n=0}^{\infty}\,\int_0^\infty\dd p_{z}\\
  &\quad\times\mathcal F(E_{d,n,j},E_{s,n+1,j};p_z^2+M_dM_s+j\Lambda^2,w).
 \end{aligned}
 \label{eq:kstar_kernels}
\end{equation}
For $M_d\ne M_s$, the energy required to raise a quark by one Landau level depends on its flavor. This lifts the degeneracy of the circular modes. Setting $M_d=M_s$ in Eq.~\eqref{eq:kstar_kernels} recovers Eq.~\eqref{eq:phi_kernels}.

The sign of the RPA series follows from the first interaction insertion. A source couples to the physical spatial current through $-h_i j^i$ in the Hamiltonian density, with the conjugate term for $K^{*0}$. Since $\mathcal H_{\rm int}=-\mathcal L_{\rm int}$, the thermal expansion inserts $+\int\dd\tau\,\dd^3x\,\mathcal L_{\rm int}$. For a fixed spatial component $i$, the metric and $\sum_a\lambda^a_{rs}\lambda^a_{tu}=2\delta_{ru}\delta_{st}$ give
\[
 \mathcal L_{V,i}\supset \frac{g}{2}(j_\phi^i)^2+g\,j_K^{i\dagger}j_K^i .
\]
There are two direct contractions for $\phi$ and one for $K^{*0}$. Equation~\eqref{eq:vector_loop} already includes the sign of the fermion loop. In either channel, the projected current correlator is therefore $C=\Pi+g\Pi^2+\cdots=\Pi/(1-g\Pi)$. The corresponding propagator $D=g+g^2C$ and its spectral function are
\begin{equation}
 \begin{aligned}
 D_{V,\lambda}(w)&=\frac{g}{1-g\Pi_{V,\lambda}(w)},\\
 \xi_{V,\lambda}(\omega)&=\frac{1}{\pi}\operatorname{Im}D_{V,\lambda}(\omega+i0^+).
 \end{aligned}
 \label{eq:rpa}
\end{equation}
The contact term is real, and the common factor $g^2$ cancels in the normalized current ratio.

With the quark masses fixed by Eq.~\eqref{eq:gap}, the pole mass $M_{V,\lambda}$ of meson $V$ with spin projection $\lambda$ satisfies
\begin{equation}
 \begin{gathered}
 1-g\Pi_{\phi,\lambda}\bigl(M_{\phi,\lambda};T,eB;M_s,M_s\bigr)=0,\\
 1-g\Pi_{K,\lambda}\bigl(M_{K^{*0},\lambda};T,eB;M_d,M_s\bigr)=0,\\
 \lambda=0,+,-.
 \end{gathered}
 \label{eq:meson_gap}
\end{equation}
There are two independent pole equations for $\phi$ and three for $K^{*0}$. The lowest allowed pair thresholds for $K^{*0}$ are
\begin{equation}
 \begin{aligned}
 \omega_{{\rm th},0}&=M_d+M_s,\\
 \omega_{{\rm th},+}&=\sqrt{M_d^2+2b}+M_s,\\
 \omega_{{\rm th},-}&=M_d+\sqrt{M_s^2+2b},
 \end{aligned}
 \label{eq:threshold}
\end{equation}
and setting $M_d=M_s$ gives the $\phi$ thresholds. Reversing the field interchanges the circular labels. For each polarization, $|A-B|$ attains its maximum at $p_z=0$ and $n=j=0$ because increasing $p_z^2$, $n$, or $j$ adds the same amount to both squared energies. The upper edge of the scattering cut is thus $\omega_{{\rm sc},\lambda}=|A_{\lambda 00}(0)-B_{\lambda 00}(0)|$. For the longitudinal $\phi$ mode, this edge lies at zero energy.

We look for real poles in the gap $\omega_{{\rm sc},\lambda}<M_{V,\lambda}<\omega_{{\rm th},\lambda}$, where $\operatorname{Im}\Pi_{V,\lambda}=0$. Near a simple pole,
\begin{equation}
 \begin{aligned}
 D_{V,\lambda}(w)&\simeq-\frac{Z_{V,\lambda}}{w^2-M_{V,\lambda}^2},\\
 Z_{V,\lambda}&=\left[
 \frac{\partial\Pi_{V,\lambda}}{\partial w^2}
 \right]^{-1}_{w^2=M_{V,\lambda}^2}.
 \end{aligned}
 \label{eq:pole_residue}
\end{equation}
We refer to the coefficient $Z_{V,\lambda}$ of $(M_{V,\lambda}^2-w^2)^{-1}$ as the pole residue. To resolve poles near threshold, we solve for $\ln[(\omega_{\rm th}-M)/\mathrm{GeV}]$ and require $Z_{V,\lambda}>0$. Just below threshold, the lowest allowed pair of Landau levels contributes a term proportional to $(\omega_{\rm th}^2-w^2)^{-1/2}$ to $\Pi$. The resulting large slope implies a small residue by Eq.~\eqref{eq:pole_residue}. A similar threshold singularity in the neutral-pion channel arises from a quark and an antiquark in the lowest Landau level~\cite{Sheng2021Pion}. In the vector channels, only the longitudinal mode admits this pair.

\subsection{Thermal occupations and spectral weights}
For a meson at rest, the Bose--Einstein occupation of spin state $\lambda$ is $n_\lambda=n_B(M_{V,\lambda})$, where $n_B(E)=(e^{E/T}-1)^{-1}$. Each state contributes $n_\lambda$ to the quasiparticle population and $Z_{V,\lambda}n_\lambda$ to the pole part of the thermal spectral moment. The corresponding longitudinal fractions are
\begin{equation}
 \rho_{00,V}^{\rm qp}=\frac{n_0}{\sum_\lambda n_\lambda},\qquad
 R_{00,V}^{\rm pole}=\frac{Z_{V,0}n_0}{\sum_\lambda Z_{V,\lambda}n_\lambda}.
 \label{eq:qp}
\end{equation}
The two fractions coincide for spin-independent residues.

To obtain the longitudinal fraction $R_{00,V}^{\rm cur}$ of the thermal current spectrum, we include the quark--antiquark continuum up to energy $\Omega$. Suppressing the meson label in the individual weights, we define
\begin{align}
 I_\lambda&=I_\lambda^b+I_\lambda^c,\qquad I_\lambda^b=Z_\lambda n_B(M_\lambda),\nonumber\\
 I_\lambda^c&=\int_{\omega_{{\rm th},\lambda}}^{\Omega}
 \dd\omega\,2\omega n_B(\omega)\xi_\lambda(\omega),
 \label{eq:weight}\\
 R_{00,V}^{\rm cur}&=\frac{I_{0,V}}{I_{0,V}+I_{+,V}+I_{-,V}}.
 \label{eq:currentratio}
\end{align}
At positive energies, the factor $2\omega$ converts the pole delta function in $\omega^2$ into a delta function in $\omega$. We take $\Omega=5\GeV$ unless otherwise stated. Thermal scattering enters $\Pi$, but the scattering cut lies outside the integration range in Eq.~\eqref{eq:weight}. The PV subtraction can make the spectrum locally negative, so $R_{00,V}^{\rm cur}$ need not be a probability.

We refer to $R_{00,V}^{\rm cur}$ as the longitudinal current fraction. We normalize the pole and continuum contributions together. Other prescriptions normalize bound states and resonances separately~\cite{Sheng2024} or place an on-shell energy factor outside the integral~\cite{Dong2024}.

We split the real-axis integral at the thresholds. For selected weak fields, we deform the portion of the contour below $2.6\GeV$ into the upper half-plane while keeping its endpoints fixed. To locate zeros of $1-g\Pi_\lambda$ between the two contours, we initialize the search using threshold expansions or real-axis zeros of $\operatorname{Re}(1-g\Pi_\lambda)$. We include the residues of the enclosed poles before subtracting the contribution of the real pole.

We reconstruct the ratios in Eq.~\eqref{eq:qp} from the stored pole masses and residues.\footnote{OpenAI Codex assisted with the analysis scripts and the weak-field expansion in Eqs.~\eqref{eq:singular_kernel} and~\eqref{eq:weak_residues}.}

For brevity, we usually omit the subscript $00$ on longitudinal fractions. We define the differences between channels in the order $K^{*0}$ minus $\phi$,
\begin{equation}
 \begin{aligned}
 \Delta\rho^{\rm qp}&=\rho_K^{\rm qp}-\rho_\phi^{\rm qp},\\
 \Delta R^{\rm pole}&=R_K^{\rm pole}-R_\phi^{\rm pole},\\
 \Delta R&=R_K^{\rm cur}-R_\phi^{\rm cur}.
 \end{aligned}
\end{equation}

\section{Results and discussion}
\label{sec:results}
We vary $T$ from 100 to 350~MeV at six fixed magnetic fields and $eB/m_\pi^2$ from 0.01 to 10 at six fixed temperatures. Including additional temperatures near the zeros of $\Delta R$, we sample 880 distinct $(T,eB)$ pairs. At each point, we use the same self-consistent quark masses in both channels. For every polarization in each channel, we find a pole with positive residue between the scattering and pair cuts.

\begin{figure*}[!tp]
 \centering
 \includegraphics[width=.87\textwidth]{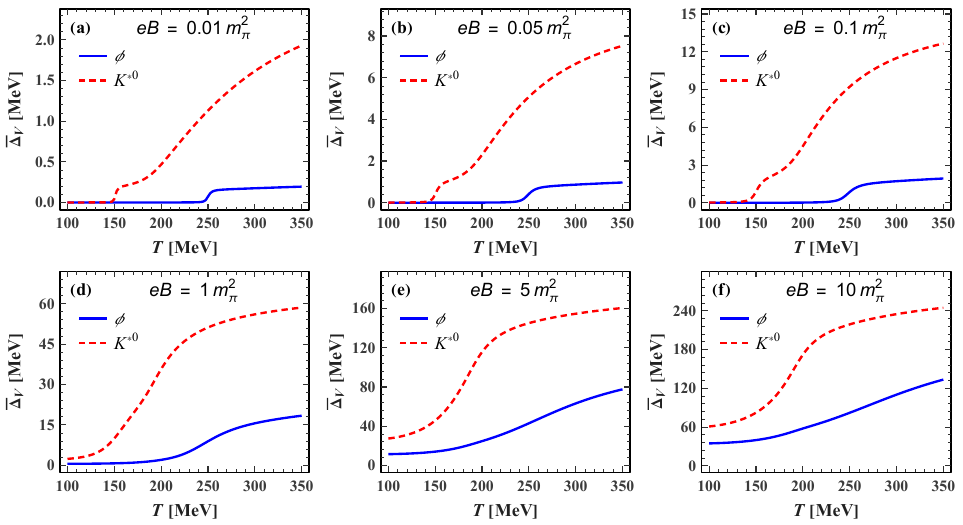}
 \caption{Mean transverse--longitudinal mass gap $\overline{\Delta}_V$ for $\phi$ (solid blue) and $K^{*0}$ (dashed red) at six magnetic field strengths. The curves connect results at 2.5~MeV intervals from 100 to 350~MeV. The vertical scales differ between panels.}
 \label{fig:splitting1}
\end{figure*}

\begin{figure*}[!tp]
 \centering
 \includegraphics[width=.87\textwidth]{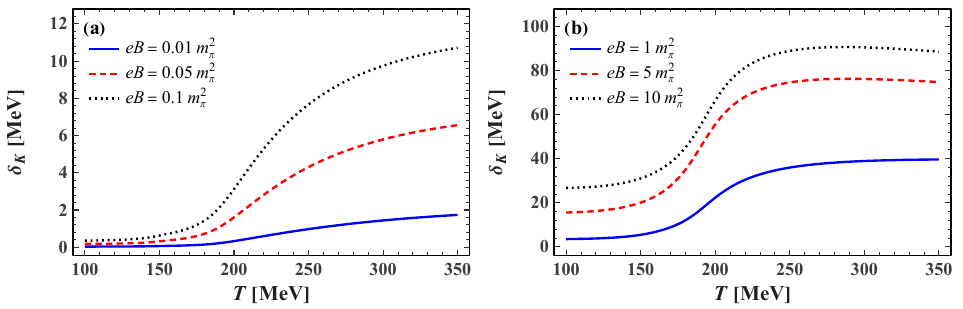}
 \caption{Half the mass splitting between the circular $K^{*0}$ modes, $\delta_K=(M_{K,+}-M_{K,-})/2$. In each panel, the solid blue, dashed red, and dotted black curves correspond to increasing field strength. The two circular $\phi$ modes are degenerate.}
 \label{fig:splitting2}
\end{figure*}

\subsection{Magnetic mass splitting}
From the pole masses in Eq.~\eqref{eq:meson_gap}, we define the mean transverse--longitudinal mass gap and half the mass splitting between the circular modes,
\begin{equation}
 \begin{aligned}
 \overline{\Delta}_V&=\frac{M_{V,+}+M_{V,-}}2-M_{V,0},\\
 \delta_V&=\frac{M_{V,+}-M_{V,-}}2.
 \end{aligned}
 \label{eq:gaps}
\end{equation}
The mean gap is larger for $K^{*0}$ than for $\phi$ at all temperatures shown in Fig.~\ref{fig:splitting1}. At weak fields, the gap increases steeply with temperature in both channels. The rise sets in at a lower temperature for $K^{*0}$ than for $\phi$. Only the $K^{*0}$ exhibits a splitting between the circular modes (Fig.~\ref{fig:splitting2}).

\begin{figure*}[!tp]
 \centering
 \includegraphics[width=.87\textwidth]{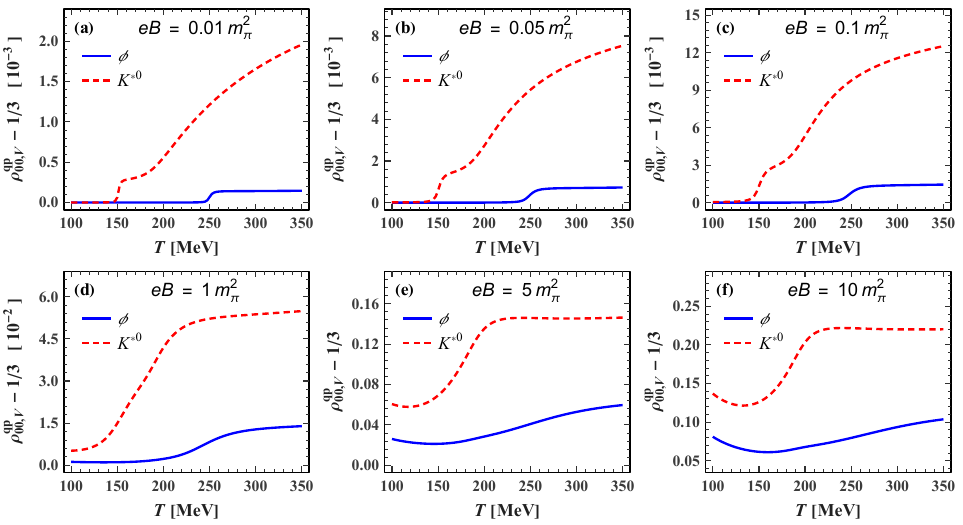}
 \caption{Deviation of the longitudinal occupation fraction $\rho_V^{\rm qp}$ from $1/3$ for $\phi$ (solid blue) and $K^{*0}$ (dashed red). The fields are the same as in Fig.~\ref{fig:splitting1}. The vertical scales differ between panels.}
 \label{fig:temperature1}
\end{figure*}

\begin{figure*}[!tp]
 \centering
 \includegraphics[width=.87\textwidth]{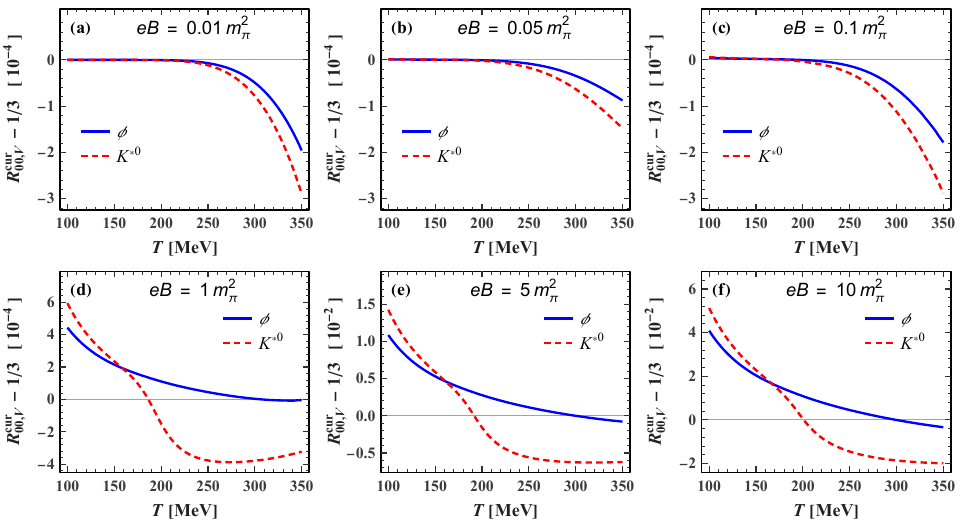}
 \caption{Deviation of the longitudinal current fraction $R_V^{\rm cur}$ from $1/3$ for $\phi$ (solid blue) and $K^{*0}$ (dashed red), including the poles and the pair continuum up to $5\GeV$. The horizontal line marks zero deviation. Panels (a)--(c) share a vertical scale.}
 \label{fig:temperature2}
\end{figure*}

The pair thresholds illustrate how the quark masses affect both splittings. By Eq.~\eqref{eq:selection}, the longitudinal mode couples to a quark and an antiquark in the same Landau level, whereas the circular modes couple to pairs in adjacent levels.

Replacing the pole masses in Eq.~\eqref{eq:gaps} by the thresholds in Eq.~\eqref{eq:threshold} and expanding at fixed constituent masses for $b\ll M_d^2,M_s^2$, we obtain
\begin{equation}
\begin{aligned}
\overline{\Delta}_{\phi}^{\rm th}&=\frac{b}{M_s}+O(b^2),\\
\overline{\Delta}_{K}^{\rm th}&=\frac{b}{2}\left(\frac{1}{M_d}+\frac{1}{M_s}\right)+O(b^2),\\
\delta_{\phi}^{\rm th}&=0,\\
\delta_{K}^{\rm th}&=\frac{b}{2}\left(\frac{1}{M_d}-\frac{1}{M_s}\right)+O(b^2).
\end{aligned}
\label{eq:thgaps}
\end{equation}
Raising the lighter $d$ quark by one Landau level requires more energy than raising the $s$ quark. This accounts for both the larger mean threshold shift for $K^{*0}$ and the splitting of its circular thresholds. Reversing the field changes the sign of $\delta_K$ and leaves $\overline{\Delta}_K$ unchanged. The ordering of the pole masses also depends on the interaction. At $T=100$~MeV and $eB=m_\pi^2$, for example, one circular $K^{*0}$ pole lies below the longitudinal pole even though $\overline{\Delta}_K>0$.

\begin{figure*}[!tp]
 \centering
 \includegraphics[width=.81\textwidth]{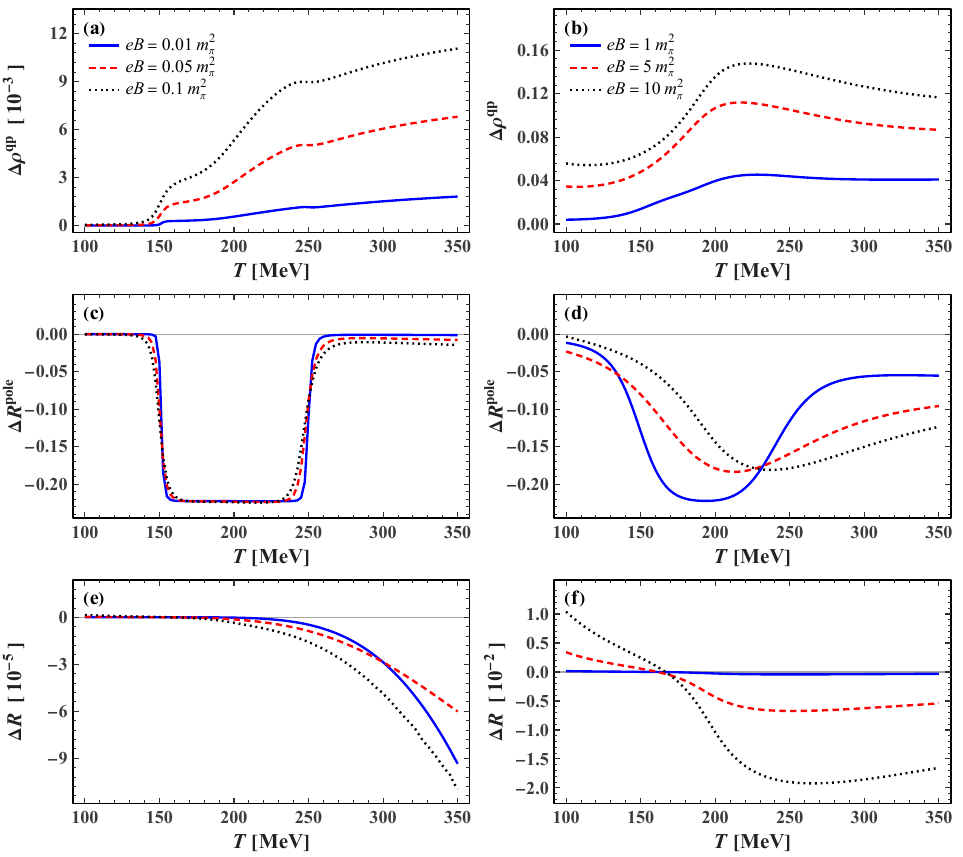}
 \caption{Differences ($K^{*0}$ minus $\phi$) between longitudinal fractions calculated from Bose occupations (top), residue-weighted poles (middle), and poles plus the pair continuum (bottom). The field labels in the top row apply to all three rows.}
 \label{fig:difference}
\end{figure*}

An earlier NJL calculation at $eB=5m_\pi^2$ placed the dissociation temperatures of the transverse and longitudinal $\phi$ modes near 215 and 270~MeV, respectively~\cite{Sheng2024}. We identify an isolated real pole with positive residue as a bound state. Near 215~MeV, our transverse pole crosses $2M_s$ but remains about 67~MeV below the threshold $M_s+\sqrt{M_s^2+2b}$ for adjacent Landau levels~\cite{Carlomagno2022,Sheng2024}. At 250~MeV we still find a bound-state pole in each of the three polarizations, giving $\rho_\phi^{\rm qp}\simeq0.37$, compared with unity in Ref.~\cite{Sheng2024}. At 270~MeV the longitudinal threshold is $2M_s=0.7794\GeV$. We still find a zero of $1-g\Pi_{\phi,0}$ at $0.7692\GeV$ with $Z_{\phi,0}\simeq1.03$. The origin of the discrepancy for the longitudinal mode remains unclear.

In the Boltzmann limit, the longitudinal occupation fraction in Eq.~\eqref{eq:qp} reduces to
\begin{equation}
 \rho_{00,V}^{\rm qp}\simeq
 \left[1+2e^{-\overline{\Delta}_V/T}\cosh(\delta_V/T)\right]^{-1}.
 \label{eq:boltzmann}
\end{equation}
A larger $\overline{\Delta}_V$ favors longitudinal occupation. At fixed $\overline{\Delta}_V$, increasing $|\delta_V|$ increases the transverse population relative to the longitudinal one. We use the full Bose--Einstein distribution in all figures.

\subsection{Effect of pole residues on the longitudinal fraction}
For $K^{*0}$, the effect of the larger mean gap outweighs that of the circular splitting. Throughout the scans we find $\rho_K^{\rm qp}>\rho_\phi^{\rm qp}>1/3$ (Fig.~\ref{fig:temperature1}).

The ordering of the longitudinal current fractions depends on temperature (Fig.~\ref{fig:temperature2}). At $eB=5m_\pi^2$, $\Delta R$ decreases from $+5.7\times10^{-4}$ at 150~MeV to $-4.3\times10^{-3}$ at 200~MeV. At the weakest fields, some values of $\Delta R$ are comparable in magnitude to the numerical uncertainty, so their signs cannot be resolved.

\begin{figure*}[!tp]
 \centering
 \includegraphics[width=.87\textwidth]{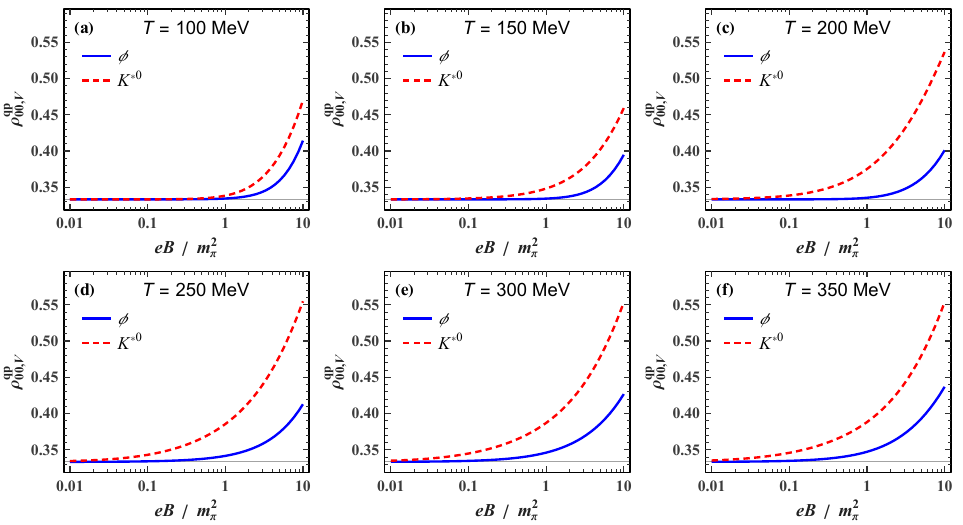}
 \caption{Longitudinal occupation fraction $\rho_V^{\rm qp}$ versus magnetic field for $\phi$ (solid blue) and $K^{*0}$ (dashed red). Panels (a)--(f) correspond to $T=100,150,200,250,300,350$~MeV, respectively. Each curve connects results at 50 field strengths. The gray line marks $1/3$.}
 \label{fig:field_qp}
\end{figure*}

To isolate the effect of the residues, we define the occupation-weighted mean transverse residue $\overline Z_{T,V}=(Z_{V,+}n_++Z_{V,-}n_-)/(n_++n_-)$. Equation~\eqref{eq:qp} then gives
\begin{equation}
 \frac{R_V^{\rm pole}}{1-R_V^{\rm pole}}=
 \frac{Z_{V,0}}{\overline Z_{T,V}}\,
 \frac{\rho_V^{\rm qp}}{1-\rho_V^{\rm qp}} .
 \label{eq:pole_ratio}
\end{equation}
In both channels, $Z_{V,0}<\overline Z_{T,V}$, although the residue of one circular $K^{*0}$ mode can fall below $Z_{K,0}$. At $eB=5m_\pi^2$ and 150~MeV, the ratio $Z_{V,0}/\overline Z_{T,V}$ is about 0.48 for $K^{*0}$ and 0.87 for $\phi$. The smaller residue ratio for $K^{*0}$ more than offsets its larger longitudinal occupation fraction, giving $R_K^{\rm pole}<R_\phi^{\rm pole}$.

Throughout the scans, $\Delta\rho^{\rm qp}>0$ and $\Delta R^{\rm pole}<0$ [Fig.~\ref{fig:difference}(a)--(d)]. At fixed field, $R_V^{\rm pole}$ decreases with temperature in both channels. The sign change in Fig.~\ref{fig:difference}(f) occurs only when the pair continuum is included.

\subsubsection{Weak-field limit of the pole contribution}
The plateau in $\Delta R^{\rm pole}$ in Fig.~\ref{fig:difference}(c) occurs in the temperature range where only the $K^{*0}$ poles approach their pair thresholds as $B\to0$. Let $\mu_1$ and $\mu_2$ denote the zero-field constituent masses at fixed $T$. We define
\begin{equation}
 \begin{aligned}
 H_V&=g^{-1}-\Pi_V^{B=0}(\mu_1+\mu_2-0^+),\\
 s_\lambda(w)&=\omega_{{\rm th},\lambda}^2-w^2 .
 \end{aligned}
 \label{eq:threshold_offset}
\end{equation}

\begin{figure*}[!tp]
 \centering
 \includegraphics[width=.87\textwidth]{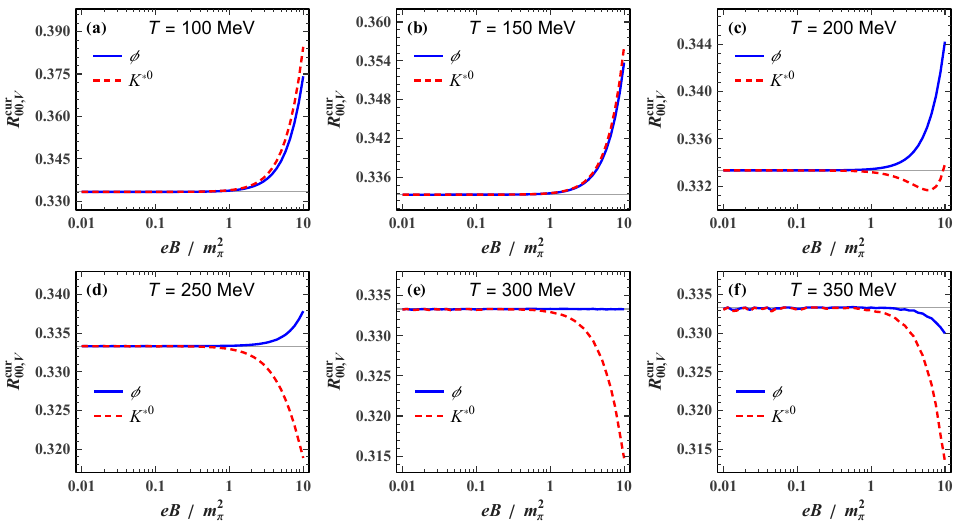}
 \caption{Longitudinal current fraction $R_V^{\rm cur}$ for $\phi$ (solid blue) and $K^{*0}$ (dashed red) at the temperatures of Fig.~\ref{fig:field_qp}. The moment includes the poles and the pair continuum up to $5\GeV$. The gray line marks $1/3$. The vertical scales differ between panels.}
 \label{fig:field_current}
\end{figure*}

For fixed $H_V>0$, consider a pole approaching threshold as $b\to0^+$. At $n=j=0$, the Landau-level pairs are $(0,0)$, $(1,0)$, and $(0,1)$ for $\lambda=0,+,-$, respectively. With $a=A_{\lambda00}(0)$ and $d=B_{\lambda00}(0)$, the pair denominator near $p_z=0$ is $(A+B)^2-w^2=s_\lambda(w)+(a+d)^2p_z^2/(ad)+O(p_z^4)$. Integrating the singular term in Eq.~\eqref{eq:general_vector_kernel} gives
\begin{equation}
 \begin{gathered}
 \Pi_\lambda(w)=\Pi_{{\rm reg},\lambda}(w)+\frac{b\eta_{\lambda0}c_\lambda}{\sqrt{s_\lambda(w)}},\\
 c_\lambda\longrightarrow c_V=\frac{N_c\sqrt{\mu_1\mu_2}}{\pi}
 [1-n_F(\mu_1)-n_F(\mu_2)] .
 \end{gathered}
 \label{eq:singular_kernel}
\end{equation}
The sum over higher levels becomes a Riemann sum with an integrable $(2nb)^{-1/2}$ singularity at the lower endpoint. Thus $\Pi_{{\rm reg},\lambda}$ tends to the same zero-field threshold value for all three polarizations. At the pole, the higher levels contribute $b\sum_{n\ge1}(nb)^{-3/2}=O(b^{-1/2})$ to $\partial\Pi/\partial w^2$, whereas the lowest allowed pair contributes $O(b^{-2})$. Equations~\eqref{eq:meson_gap} and~\eqref{eq:pole_residue} then give
\begin{equation}
 s_\lambda(M_{V,\lambda})\sim\left(\frac{b\eta_{\lambda0}c_V}{H_V}\right)^2,\quad
 Z_{V,\lambda}\sim\frac{2(b\eta_{\lambda0}c_V)^2}{H_V^3}.
 \label{eq:weak_residues}
\end{equation}
Since $\eta_{00}=1/2$ and $\eta_{\pm0}=1$, the residues approach the ratio $Z_{V,0}:Z_{V,+}:Z_{V,-}=1:4:4$. The Bose occupations become equal, so $\rho_V^{\rm qp}\to1/3$ while $R_V^{\rm pole}\to1/9$. The total pole weight vanishes as $b^2$. On this branch, the pole disappears at $B=0$, where $R_V^{\rm pole}$ is therefore undefined.

For our parameter set, $H_K$ and $H_\phi$ change sign near 152 and 251~MeV, respectively. Between these temperatures, the $\phi$ remains bound at zero field, where rotational symmetry gives $R_\phi^{\rm pole}=1/3$. The plateau in $\Delta R^{\rm pole}$ thus tends to $1/9-1/3=-2/9$. Above the second sign change, both $R_K^{\rm pole}$ and $R_\phi^{\rm pole}$ tend to $1/9$ as $b\to0^+$, so their difference vanishes. The expansion is nonuniform near $H_V=0$.

This limit assumes sharp quark levels and unmixed vector modes. The binding energy $s_\lambda(M_{V,\lambda})/(\omega_{{\rm th},\lambda}+M_{V,\lambda})$ decreases as $b^2$ and eventually falls below any fixed nonzero width. In the equal-mass example of Ref.~\cite{Carlomagno2022}, pseudoscalar--vector mixing introduces an off-diagonal term proportional to $b/\sqrt{s_0}$. This term would remain of order unity along the branch in Eq.~\eqref{eq:weak_residues}. The strength of such mixing for thermal $K^{*0}$ mesons is unknown.

\subsection{Field dependence at fixed temperature}
Reversing the magnetic field interchanges the circular modes and leaves all longitudinal fractions unchanged. This symmetry allows terms linear in $|B|$ in $\rho_V^{\rm qp}$ when the poles approach their pair thresholds [Eq.~\eqref{eq:thgaps}].

At all six temperatures, $\rho_K^{\rm qp}$, $\rho_\phi^{\rm qp}$, and their difference increase with field strength (Fig.~\ref{fig:field_qp}). The residue-weighted fraction $R_V^{\rm pole}$ remains smaller for $K^{*0}$ than for $\phi$.

Over the range $2.5\le eB/m_\pi^2\le10$, both current fractions increase with field strength at 100 and 150~MeV [Fig.~\ref{fig:field_current}(a) and (b)]. At fixed $T=200$~MeV, $R_K^{\rm cur}$ first decreases and then increases as the field grows [Fig.~\ref{fig:field_current}(c)]. At 250, 300, and 350~MeV, it decreases over the same field range. At 300~MeV, $R_\phi^{\rm cur}$ stays close to $1/3$.

\begin{figure*}[!tp]
 \centering
 \includegraphics[width=.87\textwidth]{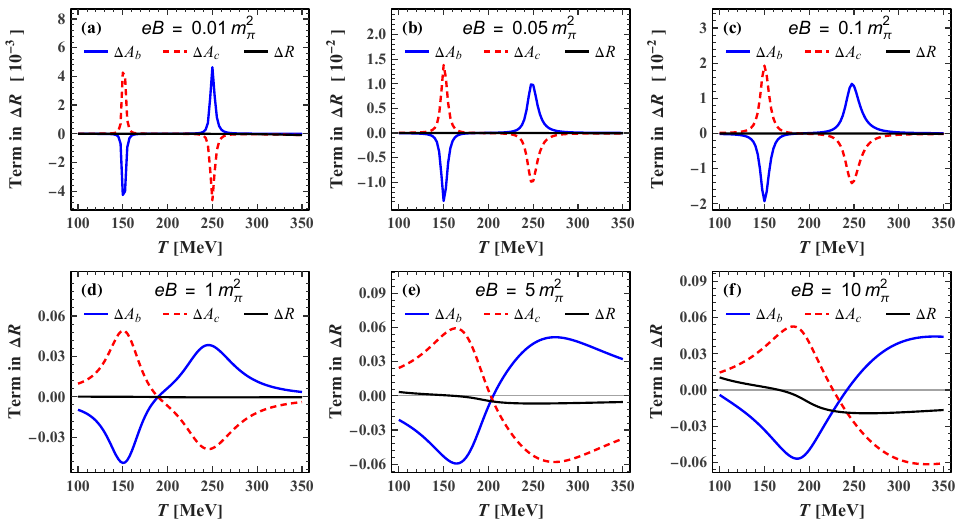}
 \caption{Difference $\Delta R=R_K^{\rm cur}-R_\phi^{\rm cur}$ (solid black) and its contributions from the poles ($\Delta A_b$, solid blue) and the pair continuum ($\Delta A_c$, dashed red). The fields are the same as in Fig.~\ref{fig:splitting1}.}
 \label{fig:decomposition}
\end{figure*}

\begin{figure*}[!tp]
 \centering
 \includegraphics[width=.87\textwidth]{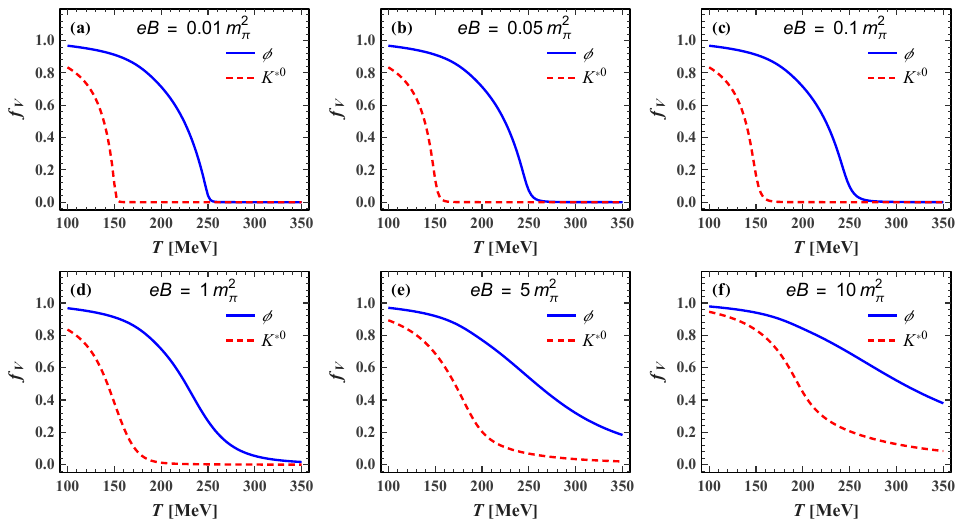}
 \caption{Fraction $f_V$ of the total thermal spectral weight carried by the poles for $\phi$ (solid blue) and $K^{*0}$ (dashed red). The fields are the same as in Fig.~\ref{fig:splitting1}. All panels share a vertical scale.}
 \label{fig:pole_fractions}
\end{figure*}

\subsection{The role of the pair continuum}
Summing over polarizations gives the total pole weight $\mathcal B_V=\sum_\lambda I_{\lambda,V}^b$ and the total pair weight $\mathcal C_V=\sum_\lambda I_{\lambda,V}^c$. Both are positive throughout the scans despite local negative contributions from the PV subtraction. We define the pole share $f_V=\mathcal B_V/(\mathcal B_V+\mathcal C_V)$ and the longitudinal fraction of the pair continuum $R_V^{\rm pair}=I_{0,V}^c/\mathcal C_V$. Equation~\eqref{eq:currentratio} then becomes
\begin{equation}
 R_V^{\rm cur}=f_V R_V^{\rm pole}+(1-f_V)R_V^{\rm pair}.
 \label{eq:mixture}
\end{equation}
The pole and pair contributions to $R_V^{\rm cur}-1/3$ are, respectively,
\begin{equation}
 \begin{aligned}
 A_{b,V}&=f_V\left(R_V^{\rm pole}-\tfrac13\right),\\
 A_{c,V}&=(1-f_V)\left(R_V^{\rm pair}-\tfrac13\right).
 \end{aligned}
 \label{eq:decomposition}
\end{equation}
At 300~MeV, $R_\phi^{\rm cur}$ stays close to $1/3$ because $A_{b,\phi}$ and $A_{c,\phi}$ nearly cancel [Fig.~\ref{fig:field_current}(e)]. A second mechanism operates at weak fields. If $f_V$ is small, even a large deviation of $R_V^{\rm pole}$ from $1/3$ contributes little to $R_V^{\rm cur}-1/3$. In the temperature range where only the $K^{*0}$ poles approach threshold as $b\to0^+$, $\Delta R^{\rm pole}\to-2/9$ [Fig.~\ref{fig:difference}(c)]. Yet the unnormalized pole contribution $I_{0,K}^b-\mathcal B_K/3\sim-2\mathcal B_K/9$ vanishes as $b^2$ [Eq.~\eqref{eq:weak_residues}]. This explains why the plateau in $\Delta R^{\rm pole}$ leaves little trace in $\Delta R$ [Figs.~\ref{fig:difference}(e) and~\ref{fig:pole_fractions}(a)--(c)].

Taking the difference between channels gives $\Delta R=\Delta A_b+\Delta A_c$, where $\Delta X=X_K-X_\phi$. At $eB=5m_\pi^2$ and 150~MeV, the positive pair contribution $\Delta A_c$ exceeds the magnitude of the negative pole contribution $\Delta A_b$ by only about $1\%$. At 200~MeV, $\Delta A_c$ offsets only about half of $|\Delta A_b|$ [Fig.~\ref{fig:decomposition}(e)]. Neither contribution changes sign between these temperatures. Over the same interval, $f_K$ falls from about $0.69$ to $0.20$ and $f_\phi$ from $0.92$ to $0.77$ [Fig.~\ref{fig:pole_fractions}(e)]. The excess continuum share in the $K^{*0}$ channel, $f_\phi-f_K$, thus grows from about $0.23$ to $0.57$ even as $\Delta R$ turns negative.

To determine when a larger continuum share reverses the ordering, we separate the effect of the different pole shares from the differences within each sector. Defining $\overline X=(X_K+X_\phi)/2$ and subtracting Eq.~\eqref{eq:mixture} for $\phi$ from that for $K^{*0}$, we obtain
\begin{equation}
 \begin{aligned}
 \Delta R &=\overline f\,\Delta R^{\rm pole}
 +(1-\overline f)\,\Delta R^{\rm pair}\\
 &\quad+\Delta f\left(\overline R^{\rm pole}-\overline R^{\rm pair}\right).
 \end{aligned}
 \label{eq:flavordecomp}
\end{equation}
If both channels had the same pole share $h$, the difference would be $D(h)=h\Delta R^{\rm pole}+(1-h)\Delta R^{\rm pair}$. For $\Omega=5\GeV$, both $D(f_K)$ and $D(f_\phi)$ are negative at every sampled point. Linearity then implies $D(h)<0$ throughout $[f_K,f_\phi]$. The first two terms of Eq.~\eqref{eq:flavordecomp} sum to $D(\overline f)$ and favor the $\phi$. The last term favors the $K^{*0}$ because $f_K<f_\phi$ and $R_V^{\rm pair}>R_V^{\rm pole}$ in both channels. The $K^{*0}$ has the larger longitudinal current fraction precisely when $(f_\phi-f_K)(\overline R^{\rm pair}-\overline R^{\rm pole})>|D(\overline f)|$.

At $eB=10m_\pi^2$ and 166~MeV, for example, the $K^{*0}$ has the smaller longitudinal fraction in each sector separately and the larger fraction in the combined spectrum. At 167~MeV, only the ordering in the combined spectrum reverses. Both channels retain poles in all three polarizations at both temperatures.

\subsection{Spectral window and thermal scattering}
At $eB=10m_\pi^2$ and 167~MeV, lowering the upper integration limit $\Omega$ from $5$ to $1.5\GeV$ changes $\Delta R$ from negative to positive. At each of the three fields $eB/m_\pi^2=1$, 5, and 10, both choices of $\Omega$ give $\Delta R>0$ at 150~MeV and $\Delta R<0$ at 200~MeV. The narrower window excludes the PV pair thresholds, although the regulator still enters $\operatorname{Re}\Pi$. Smooth energy weights can also alter the magnetic response, as found for $\phi$ in a hadronic model~\cite{Yu2026Thresholds}.

Rescaling all pair weights $I_{\lambda,V}^c\to a I_{\lambda,V}^c$ while holding the pole weights fixed leaves $R_V^{\rm pair}$ unchanged and replaces $f_V$ by $f_V/[f_V+a(1-f_V)]$. At $eB=m_\pi^2$, $T=150$~MeV, and $\Omega=5\GeV$, a reduction of about $0.04\%$ in the pair weights brings $\Delta R$ to zero. This variation measures the sensitivity of the ordering to the relative spectral weights. It provides no estimate of the theoretical uncertainty.

Since $2\omega n_B(\omega)\to2T$ as $\omega\to0^+$, the thermal moment remains sensitive to low-frequency scattering. At $eB=5m_\pi^2$, we add $\int_0^{\omega_{{\rm sc},\lambda}}\dd\omega\,2\omega n_B(\omega)\xi_\lambda(\omega)$ to each $I_\lambda$ in both channels. We denote the resulting difference ($K^{*0}$ minus $\phi$) by $\Delta R_{\rm incl}$. In this exploratory calculation, $\Delta R_{\rm incl}>0$ at both 150 and 200~MeV.

The two channels differ in which polarizations contribute to scattering. For $\phi$, the longitudinal mode connects equal Landau levels with equal quark energies. Only the transverse modes, which connect adjacent levels, contribute at positive scattering frequencies [Eqs.~\eqref{eq:selection} and~\eqref{eq:phi_kernels}]. For $K^{*0}$, the unequal quark masses allow positive-frequency scattering even at equal Landau indices.

To isolate the effect of transverse $\phi$ scattering at 200~MeV, we add only this contribution, leaving the $K^{*0}$ moment unchanged. Let $x_\phi$ be the added weight divided by $\mathcal B_\phi+\mathcal C_\phi$. Only the denominator of the $\phi$ fraction increases. We evaluate $R_V^{\rm cur}$ and $\Delta R$ before adding scattering. Since $R_K^{\rm cur}>0$, the ordering reverses when
\begin{equation}
 R_K^{\rm cur}>\frac{R_\phi^{\rm cur}}{1+x_\phi}
 \quad\Longleftrightarrow\quad
 x_\phi>-\frac{\Delta R}{R_K^{\rm cur}}.
 \label{eq:scattering_condition}
\end{equation}
The values $\Delta R\simeq-4.3\times10^{-3}$ and $R_K^{\rm cur}\simeq0.33$ [Fig.~\ref{fig:temperature2}(e)] imply that the added weight must exceed about $1.3\%$ of $\mathcal B_\phi+\mathcal C_\phi$. In our exploratory calculation, transverse $\phi$ scattering alone exceeds this threshold. The scattering integral omits static zero modes and is sensitive to narrow peaks.

The PV prescription also introduces unphysical poles in the upper half-plane. At $T=200$~MeV and $eB=5m_\pi^2$, we find a zero of $1-g\Pi_{K,-}$ near $w=(0.154836+5.8\times10^{-6}i)\GeV$, close to a regulator scattering threshold and well below the pair continuum. These poles preclude interpreting the full regulated propagator as a stable retarded response.

\section{Summary and conclusions}
\label{sec:summary}
We compared the spin-resolved spectra of $\phi$ and $K^{*0}$ mesons at rest in hot magnetized quark matter using the three-flavor NJL model. With equal $d$ and $s$ quark charges and a common vector coupling, the two channels have identical kernels when $M_d=M_s$. For the constituent masses obtained here, the larger mean transverse--longitudinal mass gap of the $K^{*0}$ favors longitudinal occupation. Its smaller residue ratio $Z_{K,0}/\overline Z_{T,K}$ more than offsets this enhancement in the pole contribution to the current spectrum. Thus $\rho_K^{\rm qp}>\rho_\phi^{\rm qp}$ and $R_K^{\rm pole}<R_\phi^{\rm pole}$ throughout our scans.

For poles approaching threshold as $b\to0^+$ at fixed $H_V>0$, Eq.~\eqref{eq:weak_residues} gives $Z_{V,\lambda}/s_\lambda(M_{V,\lambda})\to2/H_V$. The lowest allowed Landau-level pair has weight $\eta_{00}=1/2$ in the longitudinal kernel and $\eta_{\pm0}=1$ in each circular kernel. Both the binding energy measured from each mode's own threshold and the residue scale as $\eta_{\lambda0}^2$, giving the ratio $1:4:4$ for $\lambda=0,+,-$. Consequently, $\rho_V^{\rm qp}\to1/3$ while $R_V^{\rm pole}\to1/9$. The total pole weight vanishes as $b^2$, so this limiting ratio is consistent with rotational symmetry at zero field. The derivation assumes sharp quark levels and neglects pseudoscalar--vector mixing~\cite{Carlomagno2022}.

The $K^{*0}$ can have the larger longitudinal fraction in the combined spectrum even when the $\phi$ has the larger fraction in each sector separately. This reversal occurs when the larger continuum share of the $K^{*0}$ compensates for both differences [Eq.~\eqref{eq:flavordecomp}]. For $eB/m_\pi^2=1$, 5, and 10, the poles and pair continuum up to $5\GeV$ give $\Delta R>0$ at 150~MeV and $\Delta R<0$ at 200~MeV. Including positive-frequency scattering in an exploratory calculation at $eB=5m_\pi^2$ gives $\Delta R_{\rm incl}>0$ at both temperatures. The crossing of the two current fractions depends on the spectral window and cannot by itself identify a dissociation temperature.

We used a common vector coupling without fitting the vacuum $K^{*0}$ mass separately. On the regular grids, the mean-field solutions are locally stable against homogeneous scalar fluctuations. The four- and six-quark interactions alone do not ensure global stability~\cite{Osipov2006}.

The longitudinal current fraction need not coincide with the spin alignment measured in meson decays. Even for isolated poles, the current weights each occupation by its residue. A thermal quark can also change Landau levels without producing an on-shell meson. Such scattering can reverse the ordering of the current fractions at fixed pole masses and occupations [Eq.~\eqref{eq:scattering_condition}]. To predict $\rho_{00}$ in Eq.~\eqref{eq:decay}, one must determine which parts of the spectrum contribute to the selected decay channel. This requires accounting for finite meson momentum, the time evolution of the magnetic field~\cite{DengHuang2012,Tuchin2013,Li2023Field}, meson formation, and decay. Rescattering of the decay products can further modify the reconstructed $K^{*0}$ spin alignment~\cite{Li2022Rescattering}.

\begin{acknowledgments}
X.~W. was supported by the National Natural Science Foundation of China (NSFC) under grants 12675170 and 12635010 and by Anhui University of Science and Technology under grant YJ20240001. Z.~O. was supported by the Innovation and Entrepreneurship Training Program for College Students (S202510361124). M.~W. was supported by NSFC grant 12505147 and start-up grant 2024yjrc157 from Anhui University of Science and Technology.
\end{acknowledgments}

\end{document}